\documentclass[aip, apl, amsmath,amssymb, preprint,doi=true]{revtex4-1}

\usepackage[utf8]{inputenc}
\usepackage{newunicodechar}
\newunicodechar{́}{\'}

\usepackage{hyperref}
\usepackage{cleveref} 
\usepackage{graphicx}
\usepackage{dcolumn}
\usepackage{bm}

\usepackage[utf8]{inputenc}
\usepackage[T1]{fontenc}
\usepackage{mathptmx}
\usepackage{etoolbox}
\usepackage{xcolor}

\usepackage{booktabs}   
\usepackage{siunitx}    
\usepackage{threeparttable} 

\usepackage{float}

\usepackage[normalem]{ulem}

\makeatletter
\def\@email#1#2{%
 \endgroup
 \patchcmd{\titleblock@produce}
  {\frontmatter@RRAPformat}
  {\frontmatter@RRAPformat{\produce@RRAP{*#1\href{mailto:#2}{#2}}}\frontmatter@RRAPformat}
  {}{}
}%
\makeatother
\begin{document}
\raggedbottom

\newcommand{\ibg}[1]{\textcolor{red}{#1}}
\definecolor{ibg_c}{RGB}{0, 0, 255}   
\newcommand{\qq}{\mathbf{q}}


\title[]{Machine-Learning-Accelerated Crystal Structure Prediction of the Chalcohalide CuBiSeCl$_2$: Competing Phases and Optoelectronic Properties}

\author{Ibrahim Buba Garba}
\email{ibrahim-buba.garba@xalcoh.fr}
\author{Frew Gashaw Asefa}


\affiliation{Xalcoh AI, 35000 Rennes, France}

\author{Saadi Chabane}
\affiliation{CEA-LITEN Grenoble}

\author{Abdulgaffar Abdurrazaq}
\affiliation{SISSA–Scuola Internazionale Superiore di Studi Avanzati, I-34136 Trieste, Italy}

\author{Abdullahi Lawal}
\affiliation{Department of Physics, Ahmadu Bello University Zaria, Kaduna State, Nigeria}

\author{Abdulsalam Aji Suleiman}
\affiliation{Department of Engineering Fundamental Sciences, Sivas University of Science and Technology, 58000 Sivas, Türkiye}
\affiliation{Sivas Cumhuriyet University Nanophotonics Application and Research Center-CÜNAM, Sivas 58140, Türkiye}

\author{Mukhtar Lawan Adam}
\affiliation{Leverhulme Research Centre for Functional Materials Design, Materials Innovation Factory, Department of Chemistry, University of Liverpool, 51 Oxford Street, Liverpool L7 3NY, United Kingdom}
\email{mukhtar.lawan@liverpool.ac.uk}, 
\date{\today}

\begin{abstract}
Metal chalcohalides are emerging as lead-free absorber materials for optoelectronic applications owing to their tunable band gaps and chemical stability. In mixed-cation systems such as CuBiSeCl$_2$, the stereo chemically active Bi$^{3+}$ lone pair and Cu$^{+}$ delocalisation make many local coordination environments energetically accessible, resulting in a complex and largely unexplored polymorph landscape. Here we combine symmetry-constrained random crystal structure prediction (CSP) using a foundation machine-learning interatomic potential with density functional theory validation to map this landscape for the recently synthesized CuBiSeCl$_2$. This framework recovers the experimental $Pnma$ phase and identifies eight previously unreported low-energy polymorphs within 100~meV/atom. Among these, the $Cmc2_1$  and $P2_12_12_1$ phases with direct, and indirect band gaps of 1.22 and 1.10~eV, respectively, with symmetry-allowed band-edge transitions, and optical absorption in the visible range, making them promising photovoltaic absorber candidates. The polar $P3m1$ phase shows sizable Rashba spin splitting at both the valence and conduction band edges, with sizeable $\alpha_R = 1.71$~eV\,\AA\ at the VBM, suggesting potential for spintronic applications. These results demonstrate that machine-learning-accelerated structure prediction can efficiently uncover functional chalcohalide polymorphs for optoelectronic and spintronic applications.
\end{abstract}

\maketitle

\section{Introduction} The search for high-performance optoelectronic materials is central to the transition toward sustainable, low-carbon energy. In photovoltaics, lead-based halide perovskites (LHPs) have achieved remarkable power conversion efficiencies (PCEs)~\cite{NREL_2026} owing to their high absorption coefficients, long carrier lifetimes, and solution-processability, yet their poor long-term stability and lead toxicity remain critical barriers to deployment~\cite{Perovskites_review, Zhang_Snaith_2016}. Chalcogenides offer superior thermal and chemical stability, but have lower defect tolerance, high-processing cost, and lower performance relative to LHPs~\cite{Lopez_Cazorla_2025}. Advancing next-generation photovoltaics may therefore require new material class that have the chemical stability of chalcogenides with the defect tolerance of LHPs semiconductors. Chalcohalide semiconductors, compounds with both chalcogen and halogen anions have emerged as such a bridge~\cite{Zhang_2025}. They have the general formula MChX (ternary) or AMChX (quartenary), where A,~M are metal cations (e.g., Ag, Cu, Sb, Bi, Sn), Ch is a chalcogen (S, Se, Te), and X is a halogen (Cl, Br, I). The strong covalent M–Ch bonds provide chemical and thermal stability relative to the more ionic M–X bonds that drive instability in LHPs\cite{Ghorpade_2023}, while the cations with $ns^{2}$ lone pair (e.g.\ Sn$^{2+}$, \ Bi$^{3+}$, Sb$^{3+}$), analogous to Pb$^{2+}$ (hence the name "perovskite-inspired materials"), confer similar defect tolerance and dispersive band edges~\cite{Zhang_2025}.
Consequently, these materials have found diverse applications in photovoltaics, light-emitting diodes (LEDs), radiation detectors, photocatalysis, and batteries~\cite{Ghorpade_2023}. In photovoltaics, promising PCEs have been reported using ternary systems like MASbSI$_2$ (3.08\%)~\cite{Nie_2018}, $\text{Ag}_3\text{BiI}_{6-2x}\text{S}_x$ (5.4\%)~\cite{Pai_2019}, and $\text{AgBiS}_2$ (9.2\%)~\cite{Wang_2022}, as well as quaternary systems like $\text{CuBiSCl}_2$ (1.0\%)~\cite{Ming_2022} and $\text{Sn}_2\text{SbS}_2\text{I}_3$ (4.40\%)~\cite{Nie_2020}. 

The structural complexity of quaternary chalcohalides such as AMChX$_2$ and $\text{A}_2\text{MCh}_2\text{X}_3$ contrasts sharply with the simpler perovskite family (AMX$_3$, A$_2$MM$'$X$_6$), where a single anionic species and the Goldschmidt tolerance factor largely dictate the structure~\cite{Goldsmith_2019}. Introducing a chemically distinct second anion breaks the local $O_h$ symmetry: the competing bonding preferences of chalcogen (covalent) and halide (ionic) drive dimensional reduction and new structure types with no single-anion analogue~\cite{Kageyama_2018}. In quaternary systems like $\text{CuBiSeCl}_2$~\cite{Hawkins_2024} and $\text{Sn}_2\text{SbS}_2\text{I}_3$~\cite{Nie_2020}, the two cation sublattices add further complexity: the monovalent A cation (e.g.\ Cu$^+$) favours low-coordinate covalent bonding with the chalcogen~\cite{Laing_Kanatzidis_2022, Xiong_2025_Cu_coord}, while the trivalent M cation (e.g.\ Bi$^{3+}$) with its $ns^2$ lone pair drives strong second-order Jahn–Teller distortions and coordination asymmetry~\cite{Walsh_2011}. These competing structural demands produce a potential energy surface with multiple shallow minima, making unambiguous crystal structure determination challenging and creating conditions for polymorphism. 

Crystal structure prediction (CSP) combined with \textit{ab initio} density functional theory (DFT)~\cite{Oganov_2019} or machine learning potentials (MLIPs)~\cite{Li_2024} has proven effective in navigating such complex energy landscapes. For ternary silver-based chalcohalide antiperovskites Ag$_3$BC, Lopez et al.~\cite{lopez_2025} employed DFT-CSP to predict new competitive polymorphs including cubic ($P2_13$ and $I2_13$) and orthorhombic ($P2_12_12_1$ and $Pca2_1$) structures, lying below the previously characterised phases, suggesting the widely reported cubic $Pm\bar{3}m$ phase is likely metastable. In $\text{Sn}_2\text{SbS}_2\text{I}_3$, a quaternary member of $\text{A}_2\text{MCh}_2\text{X}_3$, Kavanagh et al.~\cite{Kavanagh_2021} showed that the experimentally observed centrosymmetric $Cmcm$ phase is a statistical average over locally polar $Cmc2_1$ low energy configurations, and Nicolson et al.~\cite{Nicolson_2023} later identified a lower-energy monoclinic $P2_1/c$ polymorph lying 63~meV~f.u.$^{-1}$ below $Cmcm$. Combining high-throughput DFT convex hull analysis with the \texttt{Alexandria} database~\cite{Cavignac_2026_Alexandria}, Henkel et al.~\cite{Henkel_2026} proposed 54 quaternary $\text{A}_2\text{MCh}_2\text{X}_3$ ($\text{A} = \text{Sn}, \text{Pb}$; $\text{M} = \text{Sb}, \text{Bi}, \text{In}$; $\text{Ch} = \text{Te}, \text{Se}, \text{S}$; $\text{X} = \text{Cl}, \text{Br}, \text{I}$) compounds. While all are predicted to be thermodynamically unstable at 0K DFT level, many lie close to the hull with a stability trend of $P2_1/c > Cmc2_1 > Cmcm$. They also validated their predictions by solution processing of six Sn-based systems, including the synthesis of $\text{Sn}_2\text{InS}_2\text{Br}_3$~\cite{Henkel_2026}. These examples highlight how combining crystal structure prediction with first-principles calculations enables the exploration of complex energy landscapes in chalcohalide polymorphs, guiding their synthesis and application in optoelectronic devices.

In CuBiSeCl$_2$, the experimentally reported structure adopts the orthorhombic $Pnma$ space group, and computational DFT study identified the $Cmcm$ phase as dynamically unstable at 0~K~\cite{Hawkins_2024}. However, the full polymorph landscape of this quaternary system has not been systematically explored. Here, we apply a machine-learning-accelerated CSP workflow, combining symmetry-constrained random structure generation~\cite{PyXtal_2021}, fast relaxation with a foundational machine-learning interatomic potential (fMLIP), followed by DFT validation, to map the low-energy polymorphs of CuBiSeCl$_2$. We recover the experimental $Pnma$ phase and identify new polymorphs within tens of meV/atom of the ground state, several of which are dynamically stable and display distinct electronic and optical properties. We analyse the formation energies, phonon stability, electronic structure, optical absorption, and spin texture, and discuss the implications for the broader AMChX$_2$ family as a design space for lead-free optoelectronic and spintronic applications.

\begin{figure}[H]
\centering
\includegraphics[width=1.0\columnwidth]{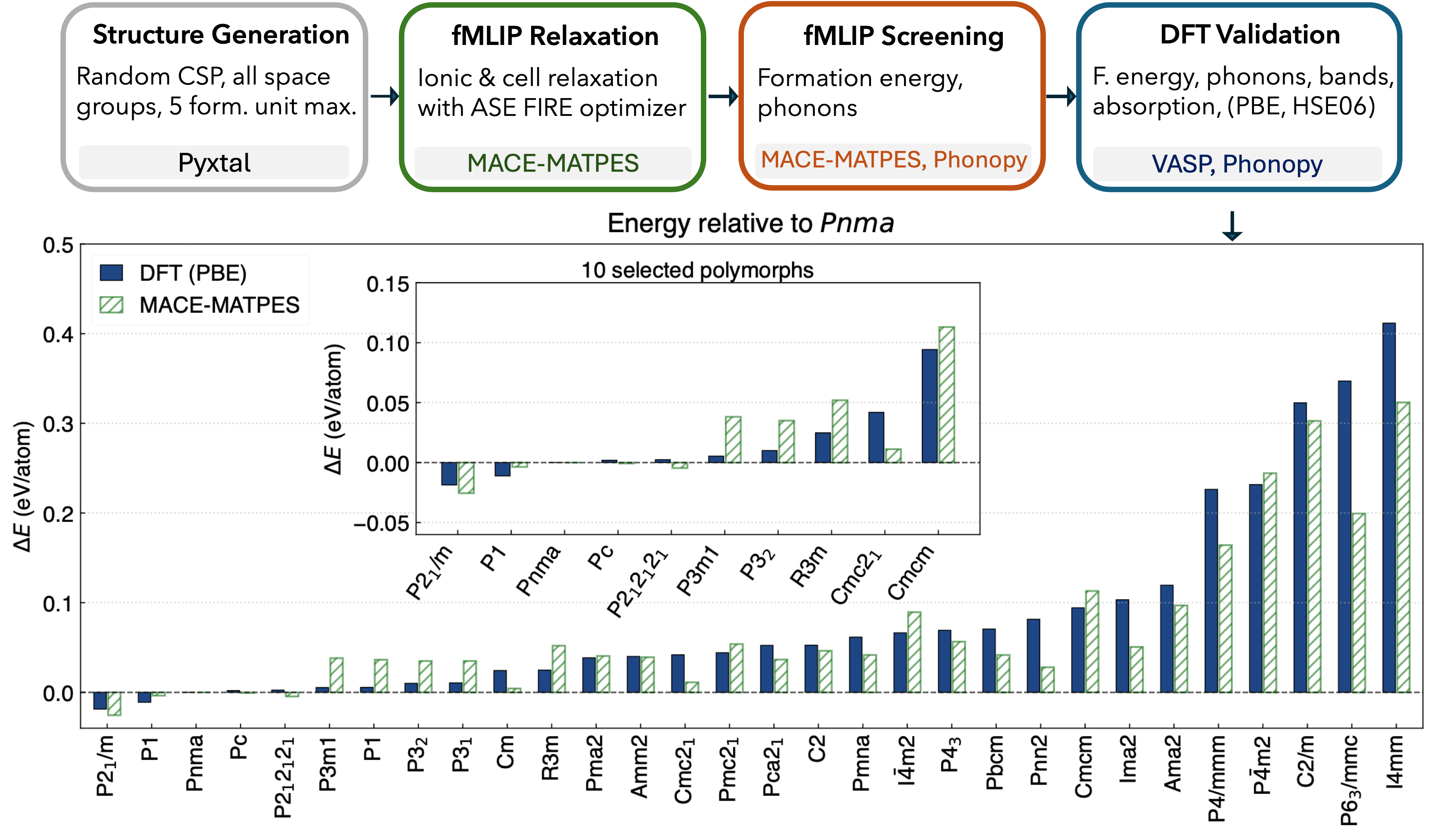}
\caption{\label{fig:30_polymorphs} Machine-learning-accelerated crystal structure prediction workflow and polymorph energy landscape of CuBiSeCl$_2$. \textit{Upper panel}: four-stage screening — random structure generation (\texttt{PyXtal}), foundation MLIP relaxation (\texttt{MACE-MATPES}), formation energy and phonon stability filtering, and final DFT validation. \textit{Lower panel}: DFT-PBE and \texttt{MACE-MATPES} relative energies $\Delta E$ for 30 predicted polymorphs, ordered by increasing energy with respect to the experimental $Pnma$ reference~\cite{Hawkins_2024} ($\Delta E = 0$, dashed line).
Inset: zoom on the 10 distinct low-energy polymorphs selected for detailed first-principles characterisation.}
\end{figure}

\begin{figure}[H]
\centering
\includegraphics[width=1.0\columnwidth]{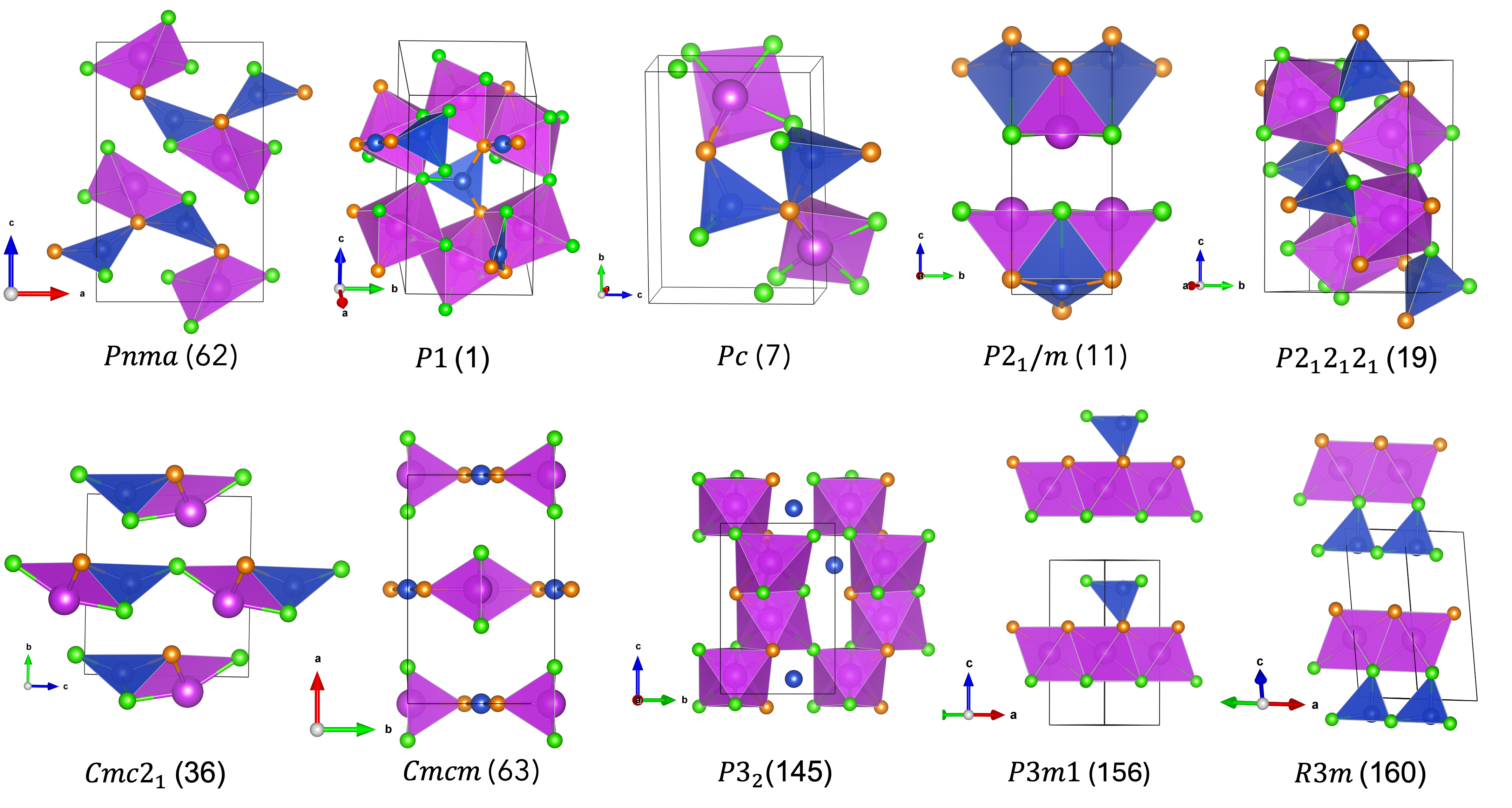}
\caption{\label{fig:10_polymorphs} Polyhedral models of ten CuBiSeCl$_2$ polymorphs showing different local coordination and dimensionality. Cu-centered \{CuSe$_m$Cl$_n$\} tetrahedra and Bi-centred \{BiSe$_m$Cl$_n$\} octahedra (purple) appear as a structural motifs, with connectivity varying from corner- to edge-sharing. Cu, Bi, Se and Cl are shown in blue, purple, orange, and green, respectively. The experimental Pnma reference~\cite{Hawkins_2024} is included. }
\end{figure}
\section{Methodology}

\subsection{Crystal Structure Prediction}

Sampling the compositional space of quaternary chalco-halide semiconductors at \textit{ab initio} accuracy is computationally challenging and often prohibitive. To address this, we combine the crystal structure prediction (CSP) algorithm \texttt{PyXtal}~\cite{PyXtal_2021} with foundation machine-learning interatomic potentials (fMLIPs)- (\texttt{MACE-MatPES-PBE-2025.2}~\cite{batatia_2023}) to efficiently explore their structural phase space. Starting from the composition of the experimentally known Pnma polymorph of CuBiSeCl$_2$~\cite{Hawkins_2024}, we generated candidate structures across all seven crystal systems (space groups 1–230) with up to Z = 4 formula units (20 atoms per unit cell) using random symmetry-constrained structure generation. For each space group and Z value, we used five independent random seeds to sample the energy landscape.
Generated structures were pre-screened by applying (i) a minimum interatomic distance filter based on scaled ionic radii (threshold = 0.80 × (r$_1$ + r$_2$) and (ii) a volume-per-atom filter (8–50 A$^{3}$/atom). We relaxed pre-screened structures in two stages using the ASE FIRE optimizer~\cite{ASE_Larsen_2017}: a coarse stage (f$_{max}$ = 0.05 eV/AA, 500 steps) followed by a tight stage (f$_{max}$ = 0.001 eV/A, 4000 steps), with cell shape and volume free to relax. Duplicate structures were removed using \texttt{pymatgen}’s StructureMatcher~\cite{Pymatgen_ONG_2013} after relaxation, retaining the lowest-energy representative for each unique topology. The MLIP-relaxed candidates were further assessed by computing (i) formation energies, (ii) energy relative to the Pnma reference 
($\Delta E = E_{Pnma} - E$), and (iii) Phonon stability was assessed within the harmonic approximation, yielding 30 candidate polymorphs for full first-principles optimization. 

\subsection{First-Principles Calculations}

All density functional theory (DFT) calculations were performed using the Vienna Ab initio Simulation Package (VASP)~\cite{Kresse_1996} with the projector-augmented-wave (PAW) method~\cite{Blochel_1994}. The generalized gradient approximation in the PBE parametrization~\cite{Blochel_1994} was used for the exchange-correlation functional. The following valence electron configurations were adopted: Cu ($3d^{10}4s^{1}$), Bi ($6s^{2}6p^{3}$), Se ($4s^{2}4p^{4}$), and Cl ($3s^{2}3p^{5}$). The plane-wave kinetic energy cutoff was set to 400~eV. Structural relaxation was performed until the total energy converged to below 10$^{-6}$ eV and all ionic forces were below $10^{-2}$ eV/\AA, with $\Gamma$-centred $\textbf{k}$-meshes generated automatically by \texttt{pymatgen}~\cite{Pymatgen_ONG_2013} at a density of 500 $\textbf{k}$-points per atom. This parameters ensured converged lattice parameters that is only 2.1\% different from the experimental Pnma phase~\cite{Hawkins_2024}.
Spin-orbit coupling (SOC) was included in all self-consistent band structure calculations given the presence of the heavy element Bi and Se atoms.
We have also used denser $\textbf{k}$-meshes (1000 $\textbf{k}$-points per atom for the SCF charge density) for electronic band gap calculations. 
Because DFT-PBE is known to underestimates band gaps, we calculated electronic structures using the HSE06 screened hybrid functional~\cite{Heyd_2004_HSE06} with SOC, which performs reliably for materials with high electronic dielectric screening~\cite{Garba_2025, Garba_2026, Frew_2024}. Optical absorption spectra were evaluated within the independent-particle approximation and scissor-shifted to match the resulting HSE06 direct band gaps.

\subsection{Phonon Calculations}
Second-order interatomic force constants (IFCs) were computed using the finite displacement method as implemented in phonopy~\cite{Togo_2023}, with a displacement amplitude of 0.01~\AA  ~with supercells methods.
Phonon band structures and projected densities of states (pDOS) were computed along the standard high-symmetry path for each space group as determined by seekpath~\cite{Hinuma_2017}. To evaluate local bonding and dynamics, we compute the norms of the interatomic force constants ($|\Phi_{ij}|$), for nearest-neighbor pairs (Bi–Se, Cu–Se, Bi–Cl and Cu–Cl) within a $3.2~\text{\AA}$ cutoff, alongside the mean-square atomic displacements (MSD) for all species. The atomic participation ratio (APR), which quantify the degree of spatial delocalization of vibrational modes, is derived from the phonon eigenvectors following Ref.~\cite{Tadano_2014,Garba_2023,Paulatto_2025_anharmonic}:

\begin{equation}\label{eq:APR}
\mathrm{APR}_{{k,s,i}} = \frac{|\mathbf{e}_{({k,s,i})}|^2}{M_{k} (N \sum_j |\mathbf{e}_{k,s,j}|^4)^{1/2}}
\end{equation}

\section{Results \& Discussion}
\subsection{Crystal structure and energy landscape}

\begin{table}[H]
\centering
\caption{Structural parameters (space group, lattice constants, angles, and atoms per unit cell), formation energies with respect to elemental composition and precursors, relative energies per formulae unit and per atom (DFT-PBE).}
\label{tab:1_crystal_data_10}
\begin{tabular}{lcccccccc}
\hline\hline
Space group & $a$ (\AA) & $b$ (\AA) & $c$ (\AA) &$N_\text{atm}$ & $\Delta H^\text{ele}_\text{f}$ (eV/f.u.) & $\Delta H^\text{pre}_\text{f}$ (eV/f.u.)  & $\Delta H_{rel}$ (meV/f.u.) & $\Delta H_{rel}$ (meV/atom) \\
$P2_1/m$ (No. 11)    & 7.650  & 4.181  & 10.286 & 10 & -3.106 & -0.268 & -94 & -19 \\
$P1$ (No. 1)          & 6.764  & 7.165  & 12.290 & 20 & -3.068 & -0.230 & -55 & -11 \\
$Pnma$ (No. 62)       & 8.773  & 4.092  & 13.641 & 20 & -3.012 & -0.175 & 0   & 0   \\
$Pc$ (No. 7)          & 3.924  & 9.461  & 6.695  & 10 & -3.003 & -0.165 & 10  & 2   \\
$P2_12_12_1$ (No. 19) & 6.272  & 7.475  & 11.338 & 20 & -3.000 & -0.162 & 12  & 2   \\
$P3m1$ (No. 156)      & 4.037  & 4.037  & 10.467 & 5  & -2.985 & -0.148 & 27  & 5   \\
$P3_2$ (No. 145)      & 7.591  & 7.591  & 9.796  & 15 & -2.962 & -0.125 & 50  & 10  \\
$R3m$ (No. 160)       & 4.021  & 4.021  & 14.073 & 5  & -2.888 & -0.051 & 124 & 25  \\
$Cmc2_1$ (No. 36)     & 6.630  & 11.735 & 4.000  & 10 & -2.729 & 0.109  & 283 & 57  \\
$Cmcm$ (No. 63)       & 11.384 & 7.316  & 8.370  & 20 & -2.541 & 0.297  & 471 & 94  \\
\hline\hline
\end{tabular}
\end{table}

We perform random, symmetry-constrained structure generation for CuBiSeCl$_2$ across all 230 space groups with up to $Z = 4$ formula units (20 atoms per unit cell) using \texttt{PyXtal}~\cite{PyXtal_2021}. For each space group and $Z$ value, five independent random seeds are used to sample the energy landscape, yielding 1148 candidate structures, most of which have $P1$ symmetry and duplicates. After pre-screening by interatomic distance and volume filters, two-stage fMLIP relaxation (\texttt{MACE-MATPES})~\cite{batatia_2023}, \texttt{pymatgen}'s structure-matcher deduplication~\cite{Pymatgen_ONG_2013} (distance: 0.2, fractional length tolerance: 0.2, and lattice angle tolerance: $5^\circ$), we filtered 30 candidates for initial first-principles relaxation. \texttt{MACE-MATPES} is trained on Materials Project data~\cite{Jain_2013_MP}.
Finally, 10 unique polymorphs were retained for detailed first-principles analysis (see Methods).
Figure~\ref{fig:30_polymorphs} shows workflow and the energy ranking of the candidate polymorphs after DFT validation; structural details are listed in Table~\ref{tab:1_crystal_data_10}. Data for the remaining 20 are given in Table S1. Notably, we recover both the experimentally reported Pnma structure and the theoretically predicted Cmcm ($63$)~\cite{Hawkins_2024}, confirming the validity of our method. \texttt{ICSD} searches for this composition (Cu-Bi-Se-Cl) revealed only the stoichiometric $Pnma$ polymorphs (IDs: 176683 and 176551) alongside non-stoichiometric $P6m$ (ID: 247004) and $Pnnm$ (ID: 424376).
On the otherhand, the Cmcm phase ($63$) is the only CuBiSeCl$_2$ polymorph currently indexed in major computational materials databases, appearing in \texttt{OQMD}~\cite{Saal_2013_OQMD} (ID: 1755015) and \texttt{Alexandria}~\cite{Cavignac_2026_Alexandria} (ID: agm002142508), while no entry for this composition was found in the \texttt{Materials Project}~\cite{Jain_2013_MP} or \texttt{MatterVerse}~\cite{Chen_2022_matterverse}. Together with the experimentally reported Pnma phase~\cite{Hawkins_2024}, the remaining unique 8 structures identified in this work represent, to our knowledge, new candidate polymorphs not previously reported in the literature.

Among the new candidates, we identify structures with distinct topology and local coordination environments\cite{Pymatgen_ONG_2013}. Figure~\ref{fig:10_polymorphs} highlights examples, including 3D corner-sharing Bi-octahedra in $P2_12_12_1$ ($19$), face-sharing layered structures in $P3m1$ ($156$) where {BiCh$_m$X$_n$} octahedral sheets are separated by Cu-centred tetrahedra, a structural motif also found in well-known ternary chalcohalides such as BiTeI~\cite{Ishizaka_2011}. 
Bi predominantly adopts octahedral coordination ($\text{CN} = 6$), with fewer $\text{CN} = 4, 5$ environments, while Cu predominantly adopts tetrahedral coordination  ($\text{CN} = 4$) with fewer planar and linear cases, as shown in Figure~S1--S2.

\subsection{Thermodynamic stability}

To assess the chemical stability of the candidate polymorphs, we compute formation energies $\Delta H_f$ at the PBE level using DFT-relaxed structures (see Methods). The formation energies, shown in Table~\ref{tab:1_crystal_data_10}, range from $-3.10$ to $-2.54$~eV per formula unit; all are negative, confirming thermodynamic accessibility with respect to the constituent elements. Notably, P$2_1$/m ($11$) and P${1}$ ($1$) lie 94 and 55~meV/fu below the experimental Pnma reference, suggesting they may represent more stable phases not yet synthesised. Several others — including Pc ($7$) at 10~meV/fu and P$2_12_12_1$ ($19$) at 12~meV/fu  are above Pnma, and competitive within the thermal energy at room temperature ($k_\text{B}T \approx 26$~meV). As shown in Figure~\ref{fig:30_polymorphs}, the \texttt{MACE-MATPES} energy rankings closely mirror the DFT (PBE) values and reproduce the overall trend well. Noticeable differences arise in a few cases, where the \texttt{MACE-MATPES} energy is higher than the DFT value by 37~meV/atom for $P3m1$, and lower by 46~meV/atom for $Cmc2_1$ (inset).

Convex hull analysis at the DFT level provides a rigorous thermodynamic stability criterion and for quaternary CuBiSeCl$_2$ it requires computing the total energies of all competing binary and ternary phases in the Cu--Bi--Se--Cl chemical space, which demands prohibitive tens to hundreds of additional calculations. As an alternative, we evaluate thermodynamic stability against the experimental precursor route ($3\text{CuCl} + \text{Bi}_2\text{Se}_3 + \text{BiCl}_3 \rightarrow 3\text{CuBiSeCl}_2$), which is directly relevant to the synthesis conditions of Hawkins et al.~\cite{Hawkins_2024} and provides a practical stability criterion for experimentally accessible phases. As shown in Table~\ref{tab:1_crystal_data_10}, only 8 of the 10 polymorphs exhibit a negative decomposition energy ($\Delta H_\text{f}^\text{prec}$), confirming their synthesis accessibility via the solid-state reaction described by Hawkins et al.~\cite{Hawkins_2024}. The remaining two polymorphs are unstable relative to the precursors: $Cmc2_1$ ($36$), and $Cmcm$ ($63$), with positive formation energy of 109 and 297 meV/f.u., respectively. Interestingly, the sulfur analogue $\text{CuBiSCl}_2$ adopts the $Cmcm$ ($63$) structure when synthesized via the analogous precursor route~\cite{Ming_2022}. This implies that substituting Se with the smaller, more electronegative sulfur stabilizes the $Cmcm$ structure relative to its precursors, pointing to an anion-driven stability crossover that warrants further exploration.

Polymorphs in which Bi adopts octahedral coordination (CN~=~6) are among the lower-energy structures (Figure~S1), consistent with the known preference of Bi$^{3+}$ for {BiX$_6$} environments in halide perovskites~\cite{Volonakis_2016} and {BiCh$_m$X$_n$} in mixed-anion chalcohalides~\cite{Walsh_2011}. As Figure~S1 and Table~S2 indicate, Bi coordination alone does not determine thermodynamic stability since the full anion arrangement and Cu sublattice geometry play equally important roles. A clear picture emerge for the cases in which Cu adopts tetrahedral coordination (CN~=~4)~\cite{Xiong_2025_Cu_coord}, as shown in Figure~S2. The {BiSe$_m$Cl$_n$} octahedra vary considerably in distortion across the polymorphs, as quantified by the bond length distortion index (DI), and effective coordination number (ECN). The most regular octahedra occur in layered $P3m1$ (DI~$= 0.011$, ECN~$5.97$) and $R3m$ (DI~$= 0.026$, ECN~$5.85$), where {BiSe$_3$Cl$_3$} and {BiSe$_4$Cl$_2$} ligand arrangements approach ideal octahedral geometry. In contrast, the experimental Pnma ($62$) and P$2_12_12_1$ ($19$) consist of highly distorted {BiSe$_2$Cl$_4$} octahedron ( DI~$= 0.062$, ECN~$= 4.62$), and ( DI~$= 0.035$, ECN~$= 5.56$),  with the Bi$^{3+}$ 6s$^2$ lone pair stereoactive toward the four long Bi–Cl bonds. Disentangling the individual contributions of dimensionality, anion composition, and coordination environment and connectivity, to the energetics would require a more systematic analysis beyond the scope of the present work.

\subsection{Dynamical stability and lattice dynamics} 

To assess the dynamical stability of the CuBiSeCl$_2$ polymorphs, we compute the harmonic phonon spectrum for all ten DFT-relaxed candidates using the finite-displacement method (see Method). Six of the ten structures have no imaginary modes across the full Brillouin zone and are classified as dynamically stable while the remaining 4 display soft modes of varying degree, that may indicate saddle-point on the potential-energy surface, as shown in Figure~S3--S5. We also compare phonon spectra calculated with DFT and MACE-fMLIP across the full Brillouin zone. The two methods show consistent trends in dynamical stability, with minor differences in phonon energies attributable to small differences in equilibrium cell volume. Three notable exceptions are $P1$ (1), $P2_1/m$ (11), and $P3_2$ (145), where DFT predicts imaginary modes but MACE-fMLIP yields stable spectra (Figure~S3--S5).

\begin{figure}[H]
\centering
\includegraphics[width=1.0\columnwidth]{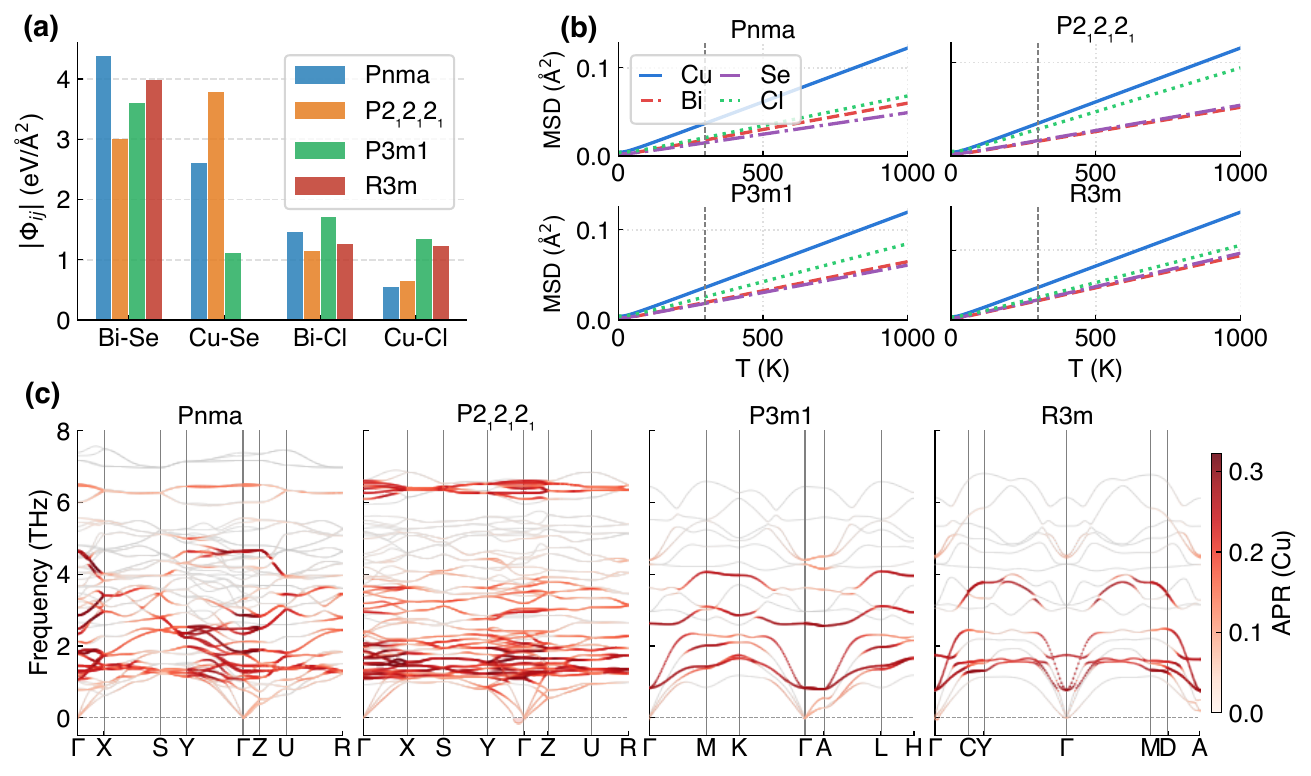}
\caption{(a) Interatomic force constant norm $|\Phi_{ij}|$ for all cation--anion pairs across four representative polymorphs: experimental $Pnma$, $P2_12_12_1$, $P3m1$, and $R3m$. (b) Mean square displacement (MSD) as a function of temperature, showing large and rapidly increasing atomic displacements of Cu relative to the other species above 300\,K. (c) Atomic participation ratio (APR) of Cu across all phonon modes, with APR\,$= 0$ indicates Cu is localised and APR\,$= 1$ indicates a fully delocalised}\label{fig:phonons_APR_FC_MSD}
\end{figure}

Cu$^+$ delocalization and the stereochemically active lone pair (SCALP) of Bi$^{3+}$ have been identified as the primary drivers of lattice softness and ultra-low thermal conductivity in CuBiSeCl$_2$ and related materials~\cite{Walsh_2011, Nielsen_2013, Shen_2024, Hao_2025, Hao_2025, Chen_2026, Mukhtar_2023}. To deepen our understanding of the microscopic origin of the dynamical properties and their connection to structural motifs, we examine the norm of the second-order force constant  between nearest cation-anion pairs $|\Phi_{ij}|$, the atomic mean-square displacement (MSD), and the atomic participation ratio (APR) of the low-frequency phonon modes. We selected four representative polymorphs with distinct coordination environments: $Pnma$ (62), $P2_12_12_1$ (19), $P3m1$ (156), and $R3m$ (160) (Figure~\ref{fig:phonons_APR_FC_MSD}), and examine these three complementary quantities. 

The results in Figure~\ref{fig:phonons_APR_FC_MSD}a show that Cu--Cl bonds have the weakest interatomic force constants of all cation-anion pairs, $\Phi_\mathrm{Cu-Cl} < 1.3$~eV\AA$^{-2}$, and indicate a correlation between the Bi coordination environment and Cu--Cl bond strength. In $Pnma$ and $P2_12_12_1$, the Bi atom resides in a distorted octahedral environment with mixed Se/Cl coordination (BiSe$_2$Cl$_4$), with stereochemically active lone pair Bi$^{3+}$ $6s^2$~\cite{Walsh_2011}. 
This distortion is accompanied by markedly weak Cu--Cl bonds, $\Phi_\mathrm{Cu-Cl} = 0.55$ and $0.64$\,eV\,\AA$^{-2}$, respectively, which is about half the values found in $P3m1$ and $R3m$ ($1.34$ and $1.23$\,eV\,\AA$^{-2}$), where Bi occupies the more symmetric BiSe$_3$Cl$_3$ octahedron and the lone pair expression relatively suppressed. Consistent with these observations, Guilmeau and coworkers~\cite{Shen_2024} recently reported in the sulfur analogue CuBiSCl$_2$ that the stereochemical activity of the Bi$^{3+}$ lone pair, combined with weak Cu$\cdots$Cl bonding, results in large anisotropic Cu vibrations and strong phonon--phonon scattering, which gives an ultra-low lattice thermal conductivity of $\kappa_L = 0.9$--$0.6$\,W\,m$^{-1}$\,K$^{-1}$ measured between 300 and 573,K~\cite{Shen_2024}.

Notably, in $P2_12_12_1$ the $\Phi_\mathrm{Cu-Se}$ is anomalously high (3.79\,eV\,\AA$^{-2}$, approaching the Bi--Se value), while Cu--Cl remains soft (0.64\,eV\,\AA$^{-2}$). This suggests a bond-stiffness compensation: SCALP-driven distortion simultaneously weakens Cu--Cl and stiffens Cu--Se. In $R3m$, the absence of any Cu--Se contact in the Cu-sublattice ($|\Phi_\mathrm{Cu-Se}| = 0$, CuCl$_4$ tetrahedra) means that all Cu bonding is carried exclusively by Cl, yet the Cu--Cl norm remains moderate (1.23\,eV\,\AA$^{-2}$), consistent with the suppressed SCALP effect in the more symmetric BiSe$_3$Cl$_3$ face-shared octahedra. Interestingly, $R3m$, is the clearest example of a natural quantum well, where the Cu-sublattice and the Bi-sublattice structurally decoupled. 
MSD shown in Figure~\ref{fig:phonons_APR_FC_MSD}b corroborate these trends: $\langle u^2_\mathrm{Cu}\rangle$ is the largest among all species in every polymorph, consistent with the weak $\Phi_\mathrm{Cu-Cl}$ identified above and with the experimentally observed large isotropic displacement parameter of Cu in CuBiSeCl$_2$~\cite{Hawkins_2024} and related materials CuBiSCl$_2$~\cite{Shen_2024}, BiCuSeO~\cite{Jain_2026}, and Cu$_4$Bi$_4$Se$_9$~\cite{Jiang_2019}. 

Figure~\ref{fig:phonons_APR_FC_MSD}c shows the atomic participation ratio (APR) of $\text{Cu}$ in all four polymorphs. APR quantifies an atom's contribution to a given vibrational mode, with values ranging from 0 (negligible) to 1 (full) participation. Consequently, the two structures exhibiting the strongest SCALP effect and weakest $\text{Cu--Cl}$ force constants—Pnma and $P2_12_12_1$—display pronounced $\text{Cu}$ delocalization extending into the optical phonon branches, a notable result given the relatively large mass of $\text{Cu}$.

\subsection{Electronic and optical properties}       

\begin{table}[H]
\centering
\caption{Calculated PBE and HSE06 band gaps for the 10 selected 
CuBiSeCl$_2$ polymorphs. Literature HSE06 and experimental values 
are included where available.}
\label{tab:bands_gaps_10}
\setlength{\tabcolsep}{10pt}
\begin{tabular}{l l S[table-format=1.2] S[table-format=1.2] l l}
\toprule
Material & Type & {PBE (eV)} & {HSE06 (eV)} & {Others (eV)} & {Exp. (eV)} \\
\midrule
$Pnma$ (62)          & direct   & 0.52 & 1.42 & 1.50$^a$, 1.45$^b$ & 1.33$^c$ \\
$P2_12_12_1$ (19)    & indirect & 0.47 & 1.10 & & \\
$Cmc2_1$ (36)        & direct   & 0.31 & 1.22 & & \\
$Cmcm$ (63)          & indirect & 0.77 & 1.75 & & \\
$P2_1/m$ (11)        & indirect & 0.07 & 0.58 & & \\
$P3m1$ (156)         & indirect & 0.13 & 0.76 & & \\
$R3m$ (160)          & direct   & 0.14 & 0.18 & & \\
$Pc$ (7)             & direct   & 0.42 & 1.20 & & \\
$P1$ (1)             & indirect & 0.88 & 1.71 & & \\
$P3_2$ (145)         & indirect & 1.21 & 2.11 & & \\
\bottomrule
\end{tabular}
\begin{tablenotes}
\footnotesize
\item $^a$ HSE06, Ref.~\cite{Hawkins_2024}
\item $^b$ HSE06, Ref.~\cite{Zhang_2026}
\item $^c$ Exp.\ UV-vis, Ref.~\cite{Zhang_2026}
\end{tablenotes}
\end{table}

\begin{figure}[H]
\centering
\includegraphics[width=1.0\columnwidth]{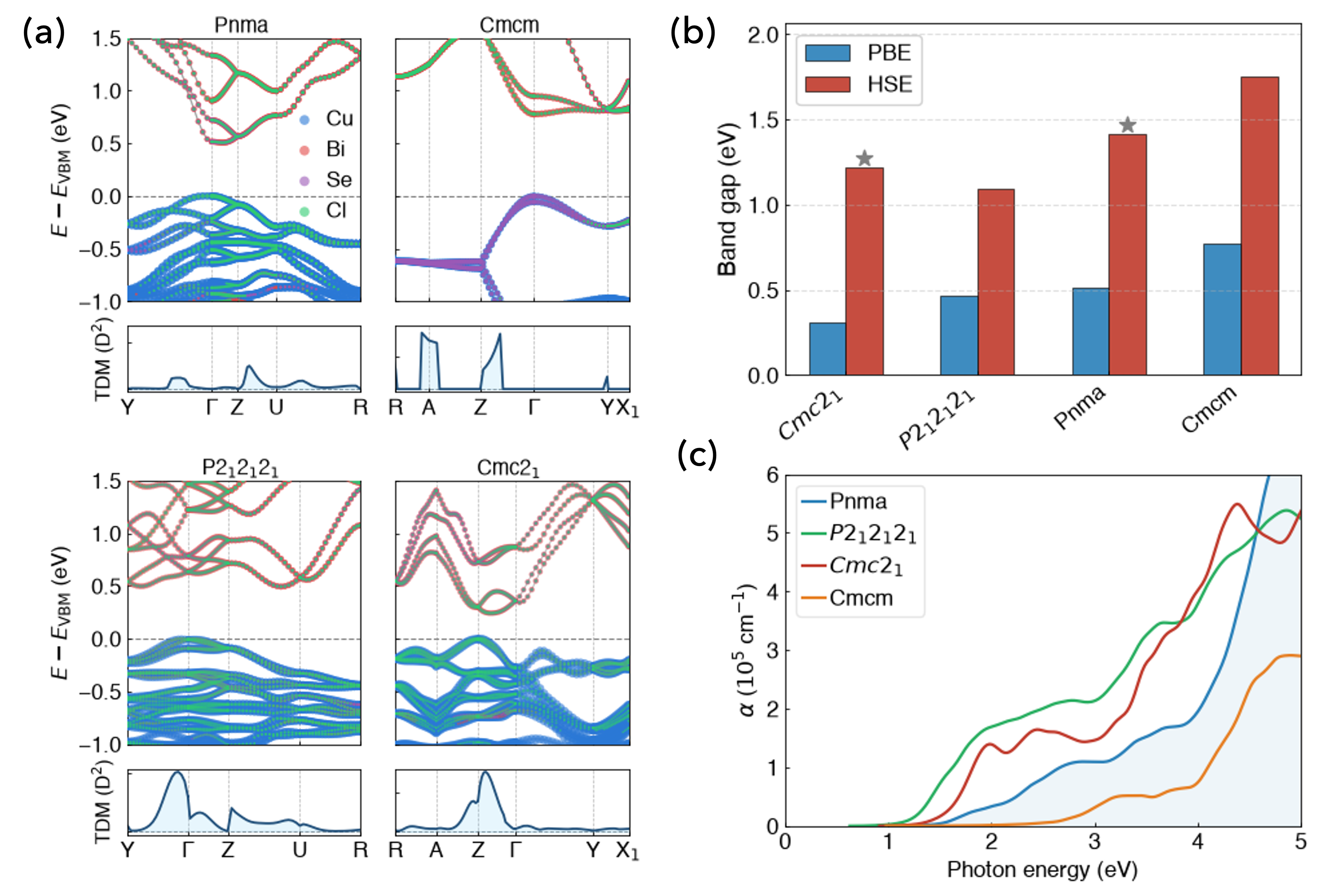}
\caption{\label{fig:10_polymorphs_bands_tdm_abs}(a) Electronic band structures and transition dipole moment (TDM) for the $Pnma$, $Cmcm$, $Cmc2_1$, and $P2_12_12_1$ polymorphs; coloured circles indicate the projected atomic orbital contributions. (b) PBE and HSE band gaps for ten representative polymorphs; stars mark direct band gaps. (c) Optical absorption coefficient computed at the PBE level with the onset rigidly shifted (scissor correction) to the HSE direct gap.}
\end{figure} 

All the 10 CuBiSeCl$_2$ polymorphs are semiconductors, with PBE band gaps spanning 0.01~eV ( P$2_1$/m (11)) to 1.19~eV ($P3_2$ (145)). HSE significantly improve the band gaps ranging from 0.18 to 2.11~eV, respectively. Spin-orbit coupling (SOC) effect is included to describe the electronic structure due to the presence of heavy elements (Bi, Se, Cu).
Table~\ref{tab:bands_gaps_10} and Figure~\ref{fig:10_polymorphs_bands_tdm_abs}b shows the band gaps of all polymorphs, including direct and indirect band gaps. Consistent with experiment on the $Pnma$~\cite{Hawkins_2024} phase and with other Cu(I)-based semiconductors — including binary CuI, oxychalcogenides (LaCuOS), delafossites (CuAlO$_2$), and pnictides (CaCuP)~\cite{Williamson_2017, Sun_2024} — the valence band maximum  (VBM) across all CuBiSeCl$_2$ polymorphs is dominated by Cu~3$d$ states hybridized with Se~4$p$ and/or Cl~3$p$, as shown for four representative polymorphs in Figure~\ref{fig:10_polymorphs_bands_tdm_abs}b. Band structure of the remaining materials is given in Figure~S6. The conduction band minimum, on the other hand, is dominated by Bi~$6p$ orbitals, hybridized with Se~4$p$ and/or Cl~3$p$ orbitals. However, the relative weight of these anion contributions varies with Bi- or Cu-coordination geometry.

Also shown beneath each band structure in Figure~\ref{fig:10_polymorphs_bands_tdm_abs}a, are the transition dipole moments (TDM). Higher TDM at a direct band gap is suitable for strong light absorption. For the centrosymmetric Pnma phase, optical transitions at the VBM $\Gamma$-point is parity-forbidden by inversion symmetry, as reflected by a vanishing TDM. In the $Pnma$ parent group, the effect of stereochemically active Bi$^{3+}$ $6s^2$ lone pair and bond-length asymmetry within the distorted BiSe$_m$Cl$_n$ and CuSe$_m$Cl$_n$ polyhedra can drive spontaneous symmetry breaking into non-centrosymmetric subgroups. $P2_12_12_1$, is non-centrosymmetric chiral subgroup of $Pnma$, and as shown shown in Figure~\ref{fig:10_polymorphs_bands_tdm_abs}a, exhibits a non-zero TDM at the VBM, enabling direct optical transitions that are forbidden in its parent centrosymmetric $Pnma$. The same forbidden transition can be observed be observed in $Cmcm$ with vanishing TDM at the $\Gamma$-point that becomes allowed at Z-point in its polar subgroup $Cmc2_1$. Similar behavior has been reported in Sn$_2$SbS$_2$I$_3$, where transition from the $Cmcm$ parent to the polar $Cmc2_1$ lowers the total energy and activates the otherwise parity-forbidden transitions~\cite{Nicolson_2023, Kavanagh_2021}. 

Figure~\ref{fig:10_polymorphs_bands_tdm_abs}c shows the corresponding ideal absorption spectra for these phases. The absorption spectra were computed within the independent particle approximation (IPA)~\cite{Gajdos_2006} using PBE, with the absorption onset scissor-shifted with hybrid direct band gap. Polarisation-resolved absorption is given in S7. Notably, $P2_12_12_1$ and $Cmc2_1$ have significantly stronger absorption across the visible spectrum compared to the centrosymmetric $Pnma$ and $Cmcm$ polymorphs. This enhancement in absorption, resulting from transition to non-centrosymmetric phases, directly links symmetry-allowed TDM to potential superior photovoltaic performance.

Beyond the structure--property relations identified here, the optoelectronic properties of CuBiSeCl$_2$ polymorphs can be further tuned by substitution of the Cu or Bi sublattice. A recent high-throughput DFT and machine-learning study by Henkel et al.~\cite{Henkel_2025} mapping structure-property relation on quaternary chalcohalides (A$_2$$^{+1}$M$^{+3}$Ch$_2$X$_3$) showed stability trend of $P2_1/c > Cmc2_1 > Cmcm$. They also found the $Cmcm$ and $Cmc2_1$ structure types preferentially exhibit direct band gaps, governed primarily by the choice of M$^{+3}$ cation (In, Sb, Bi) and chalcogenide anion (Te, Se, S), suggesting that replacing Bi with In or Sb could systematically shift the gap while preserving the polar symmetry identified here. In the related quaternary double-perovskite family Cs$_2$M$^{+1}$M$^{+3}$X$_6$, Volonakis et al.~\cite{Volonakis_2017} demonstrated that substituting Ag$^+$/In$^{3+}$ in M$^+$/M$^{3+}$ for the prototypical Fm$\bar{3}$m structure leads to direct band gap with visible-to-ultraviolet absorption. Taken together, these studies suggest that isoelectronic substitution on the A$^{+1}$ or M$^{+3}$ sites of AMChX$_2$ is a promising route to optimizing optoelectronic properties for photovoltaic applications.

\subsection{Rashba splitting and spin texture}

\begin{table}[H]
\centering
\caption{Rashba parameters in bulk chalcohalides.}
\label{tab:Rashba_chalcohalides}
\setlength{\tabcolsep}{10pt}
\begin{tabular}{l l l l}
\toprule
Material & Space group & $\alpha_{R}$ (eV\,\AA) & Method / Ref. \\
\midrule
CuBiSeCl$_2$ & $P3m1$ & 1.71 (VBM), 1.12 (CBM) & DFT (this work) \\
CuBiSeCl$_2$ & $R3m$  & 0.78 (VBM), 0.64 (CBM) & DFT (this work) \\ 
BiTeI        & $P3m1$ & 3.85, 4.3 (CBM) & ARPES \cite{Ishizaka_2011,Sakano_2013} \\
BiTeBr       & $P3m1$ & 2.0 (CBM)       & ARPES \cite{Sakano_2013} \\
BiTeCl       & $P3m1$ & 1.9 (CBM)       & ARPES \cite{Sakano_2013} \\
Sn$_2$SbS$_2$I$_3$  & $Cmc2_1$ & 0.105 (CBM) & DFT \cite{Bhattacharya_2023} \\
Sn$_2$SbSe$_2$I$_3$ & $Cmc2_1$ & 0.115 (CBM) & DFT \cite{Bhattacharya_2023} \\
\bottomrule
\end{tabular}
\end{table}

\begin{figure}[H]
\centering
\includegraphics[width=1.0\columnwidth]{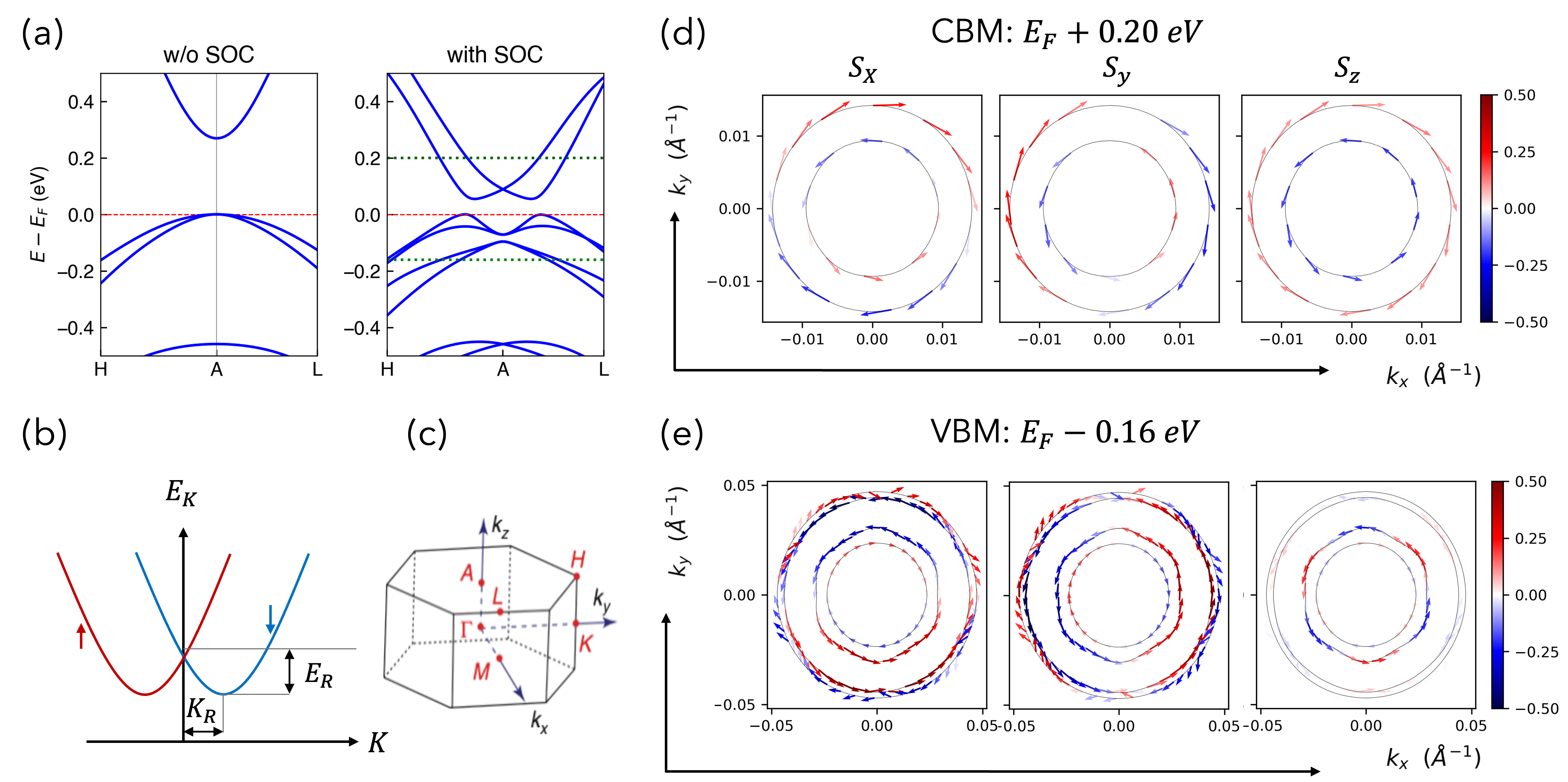}
\caption{\label{fig:Rashba} Rashba spin splitting and spin texture in CuBiSeCl$_2$ (P3$m$1, SG 156). (a) Electronic band structure along H$\to$A$\to$L without (left) and with (right) SOC, showing Rashba-split bands at both the VBM and CBM; green dotted lines mark the constant-energy contours used for the spin-texture analysis. (b) Schematic illustration of the Rashba energy $E_\mathrm{R}$ and momentum offset $k_R$. (c) Brillouin zone of the hexagonal lattice with high-symmetry points ($\Gamma$, A, H, K, L, M). (d) Fermi-surface spin textures at $E - E_F = +0.20$~eV (CBM side), showing the projected spin components $S_x$, $S_y$, and $S_z$. (e) Fermi-surface spin textures at $E - E_F = -0.16$~eV (VBM side). In (d) and (e) the arrow direction indicates the in-plane spin orientation and the colour scale gives the spin magnitude.}
\end{figure}

The Rashba effect lifts spin degeneracy via spin–orbit coupling (SOC) in non-centrosymmetric crystals. Its strength is quantified by $\alpha_R = 2E_R/k_R$, where $E_R$ is the Rashba energy and $k_R$ the momentum offset of the band extremum from the high-symmetry point (Figure~\ref{fig:Rashba}b). Large $\alpha_R$ near the Fermi level is desirable for spintronics, as it enables electric-field control of electron spins without magnetic elements~\cite{Manchon_2015}. CuBiSeCl$_2$ in the P3$m$1 polymorph (SG~156, point group $C_{3v}$) lacks inversion symmetry, making it a natural candidate for Rashba physics. This is further motivated by the well-established Rashba effects in the related ternary BiChX family (Ch\,=\,Se, Te; X\,=\,Cl, Br, I)~\cite{Ishizaka_2011}. Figure~\ref{fig:Rashba}a shows the band structure along H$\to$A$\to$L without and with SOC. Without SOC, parabolic bands with minima at A are observed. Switching on SOC lifts the spin degeneracy, producing the characteristic Rashba-split parabolas offset by $k_R$ from A at both the VBM (Cu~3$d$-derived) and CBM (Bi~6$p$-derived). Applying the Rashba model, we extract $E_R = 72$~meV, $k_R = 0.084$~\AA$^{-1}$, and $\alpha_R = 1.71$~eV\,\AA\ at the VBM, and $E_R = 34$~meV, $k_0 = 0.061$~\AA$^{-1}$, $\alpha_R = 1.12$~eV\,\AA\ at the CBM; both are nearly isotropic along A$\to$H and A$\to$L. The VBM value $\alpha_R = 1.71$~eV\,\AA\ is comparable to BiSeCl ($\alpha_R \approx 1.9$~eV\,\AA) but lower than BiTeI ($\alpha_R \approx 3.8$~eV\,\AA)~\cite{Sakano_2013}, placing CuBiSeCl$_2$ among the stronger Rashba semiconductors in the chalcohalide family (See Table~\ref{tab:Rashba_chalcohalides}). The spin textures computed with \textsc{PyProcar}~\cite{PyProcar_2020} on constant-energy contours at $E_F + 0.20$~eV (CBM side, Figure~\ref{fig:Rashba}d) and $E_F - 0.16$~eV (VBM side, Figure~\ref{fig:Rashba}e) confirm dominant in-plane components ($S_x$, $S_y$) with a finite out-of-plane contribution ($S_z$). The non-vanishing $S_z$ is an indication of a persistent spin texture (PST) along the polar $C_{3v}$ axis~\cite{Manchon_2015}.

\section{Conclusion} 
In this work, we employed a machine-learning-accelerated crystal structure prediction workflow, combining symmetry-constrained random structure generation, fast foundation MLIP relaxation, and DFT validation, to systematically explore the polymorph landscape of CuBiSeCl$_2$, a quaternary AMChX$_2$ chalcohalide. The workflow recovered the experimental $Pnma$ structure and uncovered additional polymorphs spanning a wide range of structural motifs and symmetries. Among the low-energy phases, $P2_1/m$ lies below $Pnma$ on the DFT energy surface, while $P2_12_12_1$ and $Cmc2_1$ have indirect and direct  band gaps of 1.1 and 1.2~eV, respectively, with symmetry-allowed band-edge transitions and strong optical absorption across the visible range, making them promising photovoltaic absorber candidates. The polar $P3m1$ polymorph displays large Rashba spin splitting at both the valence band maximum ($\alpha_R = 1.71$~eV\,\AA) and conduction band minimum ($\alpha_R = 1.12$~eV\,\AA), accompanied by a persistent spin texture with potential for spin-to-charge conversion and spintronic devices. 
Beyond CuBiSeCl$_2$, the polymorph topologies identified here  can also serve as templates for high-throughput screening via isoelectronic substitution across AMChX$_2$ (A\,=\,Cu, Ag, Na; M\,=\,Bi, Sb, In; Ch\,=\,Se, S, Te; X\,=\,Cl, Br, I) offering direct route to tuning optoelectronic and spintronic properties with lead-free, earth-abundant and non-toxic elements.



\section*{Author Declarations}
The authors have no conflicts to disclose.

\section*{Data Availability Statement}
Supporting data openly available in the Materials Cloud Archive.

\bibliography{main}

\end{document}